\documentclass{article}
\usepackage[utf8]{inputenc}
\usepackage[a4paper,left=3cm,right=3cm,top=3cm,bottom=3cm]{geometry}
\usepackage{amsmath}
\usepackage{enumitem}
\usepackage{tikz}
\usepackage{cite}
\usepackage[normalem]{ulem}

\usepackage{floatrow}
\usepackage{caption}

\usepackage{amssymb}
\usepackage{amsbsy}
\usepackage{bm}
\usepackage{fixmath}
\usepackage{graphicx}
\usepackage{hyperref}
\usepackage{booktabs}
\usepackage{xspace}

\newcommand{\be}{\begin{equation}}
\newcommand{\ee}{\end{equation}}

\definecolor{red}{rgb}{1,0,0}

\def\bea{\begin{eqnarray}}
\def\eea{\end{eqnarray}}
\definecolor{kkcolor}{rgb}{1,0,0}

\newcommand\kkout{\marginpar{\color{kkcolor}$\int$}\bgroup\markoverwith{\color{kkcolor}{\rule[0.4ex]{2pt}{0.8pt}}}\ULon}

\definecolor{pkcolor}{rgb}{0,0,1}

\newcommand\pkout{\marginpar{\color{pkcolor}$\int$}\bgroup\markoverwith{\color{pkcolor}{\rule[0.4ex]{2pt}{0.8pt}}}\ULon}

\definecolor{hkcolor}{rgb}{0.7,0.0,0.0}

\newcommand\hkout{\marginpar{\color{hkcolor}$\clubsuit$}\bgroup\markoverwith{\color{hkcolor}{\rule[0.4ex]{2pt}{0.8pt}}}\ULon}

\definecolor{avhcolor}{rgb}{1.0,0.0,0.0}

\newcommand\avhout{\marginpar{\color{avhcolor}$\clubsuit$}\bgroup\markoverwith{\color{avhcolor}{\rule[0.4ex]{2pt}{0.8pt}}}\ULon}

\hypersetup{
  colorlinks   = true,    
  urlcolor     = blue,    
  linkcolor    = blue,    
  citecolor    = black     
}

\newcommand{\CASCADE}{{\sc CASCADE}}
\newcommand{\KaTie}{{\sc Ka\hspace{-0.2ex}Tie}}
\newcommand{\Pythia}{{\sc PYTHIA}}
\usepackage{orcidlink}
\usepackage{authblk}
\title{Forward photon central jet production using TMDs and showering}

\author[1]{Filippo Delcarro\orcidlink{0000-0001-7636-5493}}
\author[1]{Andreas van Hameren\orcidlink{0000-0002-1794-3393}}
\author[1]{Krzysztof Kutak\orcidlink{0000-0003-1924-7372}}
\author[2]{Aleksandra Lelek\orcidlink{0000-0001-5862-2775}}

\affil[1]{Institute of Nuclear Physics, Polish Academy of Sciences, Radzikowskiego 152, 31-342 Krak\'ow, Poland}
\affil[2]{Particle Physics Group, University of Antwerp, B 2020 Antwerp, Belgium}

\date{December 2026}

\begin{document}

\maketitle
\begin{abstract}
We study forward photon production in association with a central
jet in proton--proton and proton--lead collisions at the LHC
within hybrid factorisation, using transverse momentum dependent
parton densities obtained with the Parton Branching method.
We find that the inclusion of an initial-state parton shower
has only a marginal effect on the azimuthal correlations,
while final-state radiation leads to a substantial reduction
of the cross section, particularly in the back-to-back region.
We also quantify the contribution of the quark-antiquark
annihilation channel and find a small nuclear suppression
in proton--lead collisions. Our results provide a baseline
for future studies of nonlinear small-$x$ evolution at FoCal.
\end{abstract}

\section*{Introduction}
Forward photon production in association with a jet is an important process for studying parton densities at moderate and low $x$ \cite{Jalilian-Marian:2012wwi,Rezaeian:2012wa}. It is also relevant for studies of dense systems such as quark-gluon plasma, where the photon propagates unaffected by the medium and recoils against a jet that undergoes quenching \cite{ATLAS:2019dsv,ATLAS:2026oja,Adhya:2024pgm}.

Within low-$x$ physics, the photon–jet final state is described in the Color Glass Condensate (CGC) framework \cite{Gelis:2010nm,Iancu:2026jlb} effective QCD framework for description of dense partonc systems where saturation effects are expected to be present \cite{Gribov:1983ivg,Kovchegov:2012mbw}\footnote{For a recent review of saturation searches, see \cite{Morreale:2021pnn}.}. For this process, CGC is equivalent to Improved Transverse Momentum Dependent (ITMD) factorization \cite{Kotko:2015ura,vanHameren:2016ftb}, since genuine twist contributions are absent \cite{Altinoluk:2019fui,Altinoluk:2019wyu}. In addition, the $\gamma$–jet process probes one type of gluon density, namely the dipole gluon density \cite{Dominguez:2011wm}.

When both the photon and the jet are produced at forward rapidities, this channel is considered one of the key processes for searching for saturation effects at the future ALICE forward detector FoCal \cite{ALICE:2023fov,Ganguli:2023joy,Ganguli:2025aqa}. When the photon is forward and the jet is central, the large rapidity separation opens up phase space for parton emissions, making the process similarly as in dijet case \cite{Deak:2010gk,Kutak:2012rf,vanHameren:2020rqt} well suited to studying gluons at moderate values of $x$, parton showers,Sudakov form factor, and kinematical effects associated with the off-shellness of the low-$x$ parton. Saturation effects are expected to be less important in this configuration, but they are not completely excluded as example of forward-central dijets shows \cite{Kutak:2012rf,vanHameren:2020rqt}. We will investigate possible suppression effects by comparing results obtained using transverse momentum dependent (TMD) distributions for a nuclear target with those obtained for a proton target.
Forward photon–central jet production provides a complementary observable to forward photon–forward jet production. It allows one to investigate the interplay between transverse momentum generated by parton evolution, initial- and final-state radiation, and nuclear effects accounted for in nuclear parton densities. Since the TMDs used in this work are obtained from linear 
evolution equations, our calculations provide a baseline for future comparisons with predictions accounting for nonlinear 
small-$x$ evolution \footnote{For a review of low $x$ TMDs see \cite{Caucal:2026yzl}}.

A well-established observable for probing gluon emission patterns is the azimuthal decorrelation, i.e.\ the differential distribution in the difference between the azimuthal angles of the photon and the jet \cite{Kharzeev:2004bw,Deak:2010gk}. In the so-called hybrid configuration, i.e.\ when one of the initial-state partons is on-shell and the other is an off-shell gluon \cite{Dumitru:2005gt}, the transverse momentum of the gluon provides a direct source of azimuthal decorrelation by generating a transverse momentum imbalance between the final-state particles.

Although nonlinear effects are not explicitly included in the 
evolution equations used in this work, they may be effectively 
accounted for in the nuclear parton densities extracted from 
experimental data. It is therefore of interest to investigate 
to what extent nuclear modifications of the parton densities 
lead to a suppression of the azimuthal correlations in the 
back-to-back region.
Parton showers also generate azimuthal decorrelations through additional emissions. With an appropriate choice of scale,  emissions do not change the parton-level spectra.
In the present paper, we also study the p-Pb cross section relative to the p-p cross section to analyse cold nuclear effects that can potentially lead to a reduction in the cross section.

The study is partly motivated by the results obtained in \cite{Perepelitsa:2025qpz}, where a suppression of forward dihadron azimuthal correlations at RHIC was reported.
The observation is that nuclear effects, which are effectively included in fits of parton densities, subsequently manifest themselves as a suppression of the cross section.
Although the rapidity regions in \cite{Perepelitsa:2025qpz} are different than in our study, we want to see to what degree similar nuclear effects can be seen in central jet+forward photon. In our study, we use the Parton Branching Monte Carlo framework \cite{Hautmann:2017fcj} with the parton-level event generator \KaTie\  \cite{vanHameren:2016kkz} to calculate spectra for forward photon–central jet production in p-p and p-Pb collisions.

The paper is organized as follows: in Section~\ref{Sec:Factorization} we present the hybrid factorization setup, and in Section~\ref{Sec:PBTMD} we present the Parton Branching method used to obtain the TMDs and the initial-state parton shower. Results of our calculations are presented in Section~\ref{Sec:Results}, and Section~\ref{Sec:Summary} contains the summary and conclusions.

\section{\label{Sec:Factorization}Factorization and matrix elements}
\begin{figure}

\includegraphics[width=0.85\linewidth]{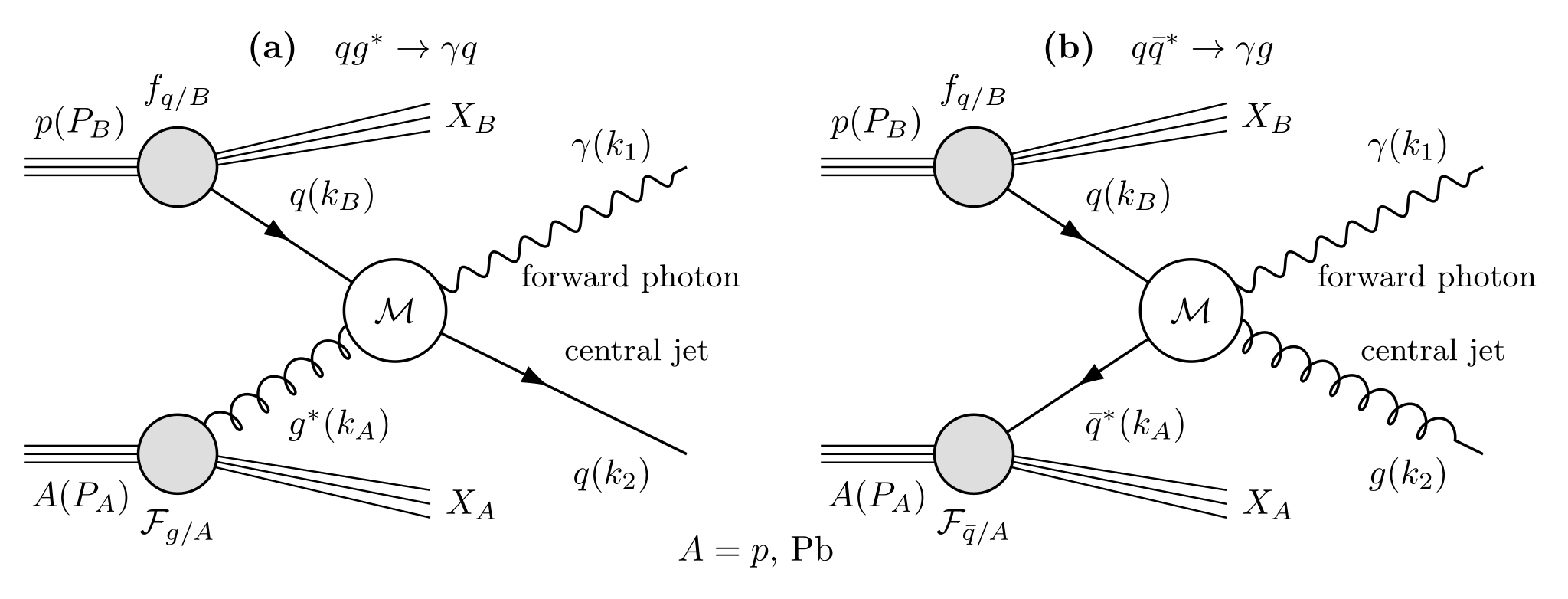}
   \caption{Diagrams showing collisions of proton (lead) with proton. (a) parton level collisions between on-shell quark and space-like gluon gives around 90$\%$ contribution to the cross-section. The process $q^*g\to\gamma q$ contributes only around 1$\%$ and is neglected in this work. (b) collisions between quark and anti-quark contribute in the order of 10$\%$. }
\label{fig:FeynmanGraphs}
\end{figure}
The expression for hybrid factorization in case of the jet-photon final state reads:
\begin{equation}
\begin{aligned}
d\sigma_{pA\rightarrow j+\gamma}
&= \sum_q \int dx_A\, dx_B \int d^2 k_T\,
\bigg[
f_{q/B}(x_B;\mu)\,
\mathcal{F}_{g/A}(x_A,k_T;\mu)\,
d\hat{\sigma}_{qg^*\rightarrow q\gamma}(x_A,x_B,k_T;\mu)
\\
&\qquad\qquad
+
f_{q/B}(x_B;\mu)\,
\mathcal{F}_{\bar q/A}(x_A,k_T;\mu)\,
d\hat{\sigma}_{q\bar q^*\rightarrow g\gamma}
(x_A,x_B,k_T;\mu)
\bigg]\,,
\end{aligned}
\label{eq:HYB_factoriz}
\end{equation}
where $\sum_q$ implies the sum over both quarks and anti-quarks, with the understanding that $\bar{q}$ represents a quark if $q$ represents an anti-quark, and vice versa. We assume $5$ active flavors
\begin{equation}
n_f=5~.
\end{equation}
Then, $f_{g/B}(x,\mu)$ and $f_{q/B}(x,\mu)$ are the collinear parton distribution functions (PDFs) for a gluon and quark (anti-quark) in target $B$ (a proton), $\mathcal{F}_{g/A}$, $\mathcal{F}_{q/A}(x,k_T,\mu)$, are the gluon and quark(anti-quark) transverse momentum dependent unintegrated PDFs (from now on referred to as TMDs) corresponding to target $A$ (proton or nucleus) and $d\sigma_{qg^*\rightarrow q\gamma}$, $d\sigma_{q\bar{q}^*\rightarrow g\gamma}$ are the leading-order (LO) partonic cross sections involving matrix elements with off-shell initial-state gluon for the process $q(k_B)+g^*(k_A)\rightarrow \gamma(k_1) + q(k_2)$ and off-shell initial-state quark(anti-quark) for the process $q(k_B)+\bar{q}^*(k_A) \rightarrow \gamma(k_1) + g(k_2)$ respectively. The process $g(k_B)+q^*(k_A)\rightarrow \gamma(k_1) + q(k_2)$ only contributes to the order of $1\%$ and is neglected in this work. The incoming momenta are
\begin{align}
    k_A^{\mu}&=x_A P_A^{\mu} + k_T^{\mu}\,, \\
    k_B^{\mu}&=x_B P_B^{\mu} \,,
\end{align}    
with $k_T\cdot P_A=k_T\cdot P_B = 0$, and where $P_A,P_B$ are the hadron momenta, which are assumed to be light-like.
The expression above is a generalized version of hybrid factorization as it includes processes with space-like quarks(anti-quarks). Although these processes are subleading compared to those involving a space-like gluon, they can be accounted for within the present formalism, based on Parton Branching Transverse Momentum Dependent parton densities~\cite{Hautmann:2017fcj,Hautmann:2017xtx}.
The parton-level processes are computed using \KaTie\cite{vanHameren:2016kkz}, which produces event files that can be used for a strictly LO analysis, or can be fed to a parton-shower Monte Carlo program for further evolution. A new version of the code can be found at $$\texttt{https://codeberg.org/hameren}$$ with its main update being the removal of dependencies on {\sc LHAPDF}~\cite{Buckley:2014ana} and {\sc TMDlib}~\cite{Hautmann:2014kza}, so that now it only requires access to the grid files encoding the PDFs.


\section{\label{Sec:PBTMD}The TMDs and the Parton Branching method}
The Parton Branching (PB) method~\cite{Hautmann:2017fcj,Hautmann:2017xtx}
was developed to use TMD parton distribution functions in the framework of parton shower Monte Carlo (MC) event generators.
The method provides the TMD evolution equations~\cite{Hautmann:2017fcj,Hautmann:2017xtx}, which can be viewed as an extension of the DGLAP~\cite{Gribov:1972ri,Lipatov:1974qm,Altarelli:1977zs,Dokshitzer:1977sg} to include the transverse momentum dependence of partons. The Sudakov form factor of the PB method is closely related~\cite{Martinez:2024mou,Lelek:2025enb} to that of the Collins-Soper-Sterman (CSS) analytical resummation framework~\cite{Collins:1984kg,Collins:2011zzd}, which is central to TMD factorization.
As in the DGLAP evolution equation, the Parton Branching (PB) evolution equation describes the evolution of parton densities as a sequence of consecutive branchings. It is implemented and solved with MC techniques in the uPDFevolv2 package~\cite{Jung:2024uwc,Hautmann:2014uua}. The parameters of the PB parton distributions at the initial evolution scale can be 
fitted~\cite{BermudezMartinez:2018fsv} to experimental data via a dedicated plugin in the xFitter~\cite{Alekhin:2014irh,xFitter:2022zjb} software. 
The obtained TMDs can then be used in Monte Carlo event generators to obtain theoretical predictions for collider observables. 
One such generator is \CASCADE3~\cite{CASCADE:2021bxe,CASCADE:2010clj} , which incorporates TMDs both in the parton-level event generation and in the initial-state shower (ISR). 
In particular, its ISR implementation closely follows the PB TMD evolution equations, ensuring a consistent treatment of PDF evolution and parton showering. The backward evolution is governed by a Sudakov form factor, similarly to standard collinear showers, but with the ratio of collinear PDFs replaced by the corresponding ratio of TMDs~\cite{CASCADE:2021bxe}. The final-state shower (FSR), in turn, can be obtained via a \Pythia~\cite{Bierlich:2022pfr} plugin.

The PB method was successfully applied to obtain precise predictions for a range of high-energy collider observables, e.g.\ inclusive deep inelastic scattering (DIS) from HERA~\cite{BermudezMartinez:2018fsv,Hautmann:2025fkw,Jung:2021mox}, Drell-Yan (DY) in p+p and p+A collisions at different center-of-mass energies and in different mass ranges~\cite{BermudezMartinez:2020tys,Bubanja:2023nrd,Favart:2026vcn,Blanco:2019qbm}, lepton-jet correlations in the DIS process~\cite{H1:2021wkz}, DY + jets~\cite{BermudezMartinez:2022bpj,Yang:2022qgk}, and dijets~\cite{Abdulhamid:2021xtt}.
The flexibility of the PB method can be used to study precisely the effects of different initial-state evolution scenarios in inclusive physical observables without introducing additional effects from parton showers or other aspects of the event generator. This is possible because the effects typically accounted for by the initial-state parton shower are already incorporated into the TMDs in the PB approach. Consequently, a change of interest can be introduced directly into the PB evolution equation, producing a new set of TMDs that can then be used directly to the matrix element (ME) calculation.
In this way, the transverse momentum $k_{\bot}$ is taken into account through the TMDs, rather than being generated by a subsequent parton shower, allowing the impact of the modification to be isolated and studied in a more controlled way.
In standard approaches, by contrast, even when one introduces a change in the PDF evolution, a parton shower is still required to generate the transverse momentum. Since the shower follows a different evolution equation, its effects can smear the impact of the modification, making it more difficult to disentangle the effects of the PDF evolution and the parton shower.
This feature of the PB method was employed e.g. to 
 account for Catani-Marchesini-Webber~\cite{Marchesini:1987cf,Catani:1990rr} (CMW) evolution with dynamic resolution scales,
to mimic the Kimber-Martin-Ryskin-Watt~\cite{Kimber:1999xc,Watt:2003mx} (KMRW) evolution to generate the transverse momentum based on ``one-step evolution'',
or to incorporate TMD splitting functions~\cite{Hautmann:2022xuc,Catani:1994sq,Gituliar:2015agu,Hentschinski:2016wya,Hentschinski:2017ayz} to account for small-$x$ evolution.
 In this work, we use the flexibility of the PB method in two ways: first, we use the PB TMDs to obtain parton-level events from \mbox{\KaTie}. 
Then, to shower those events, we use the \CASCADE\ generator. 
The TMDs used in this project follow the angular-ordered PB evolution equation. For the momentum-weighted transverse momentum dependent parton densities $x{\cal A}_a= \widetilde{{\cal A}}_a$, the evolution equation is written in terms of the DGLAP splitting functions $P_{ab}$ and the Sudakov form factors $\Delta_a$:
\begin{eqnarray}
    \widetilde{{\cal A}}_a (x, k_{\bot}^2, \mu^2) &=& \widetilde{{\cal A}}_a (x, k_{\bot}^2, \mu_0^2)\Delta_a(\mu^2, \mu_0^2) +\int\frac{\textrm{d}^2\mu_\bot^{\prime}}{\pi\mu_\bot^{\prime 2}} \Delta_a(\mu^2, \mu_\bot^{\prime 2})\Theta(\mu^2-\mu_\bot^{\prime 2})\Theta(\mu_\bot^{\prime 2}-\mu_0^2)\nonumber \\ &\times&  \sum_b \int_x^{z_M} \textrm{d}z P_{ab}^R(z, \alpha_s)\widetilde{\cal A}_b\left( \frac{x}{z}, (k_{\bot}+(1-z)\mu_\bot^{\prime})^2, \mu_\bot^{\prime 2}\right)\;.
    \label{EvolutionPB}
\end{eqnarray}
The parton species indices are indicated by the subscripts $a,b$. The variable $x$ denotes the fraction of the proton's longitudinal momentum carried by parton $a$, while $k_{\bot}$ is its two-dimensional transverse momentum. The squared modulus of the two-dimensional evolution variable $\mu_{\bot}^{\prime}$ ranges from $\mu_0^2$ to $\mu^2$, and we denote $|\mu_{\bot}^{\prime}| = \mu^{\prime}$. The splitting variable $z$ describes the transfer of longitudinal momentum from parton $b$ to parton $a$; its maximum value, set in this work to $z_M=1-10^{-5}$, is the soft-gluon resolution scale. The results in this work are obtained with a strong coupling $\alpha_s$ that is a function of the transverse momentum squared $q_{\bot}^2=(1-z)^2\mu^{\prime 2}$ of the emission at the branching, i.e.\ $\alpha_s(q_{\bot}^2)$. The cut $q_{\textrm{cut}}=1$ GeV is introduced to freeze the running coupling at small scales. The relation between the emitted transverse momentum, the splitting variable and the branching scale, and the use of $q_{\bot}$ as the argument of the running coupling originate from the angular ordering of CMW. Additionally, the $\alpha_s(q_{\bot})$ is crucial to claimn the correspondence of the PB and CSS Sudakov form factors. The Sudakov form factor can be expressed in terms of the real-emission parts of the splitting functions $P_{ab}^R$:
\begin{equation}
\Delta_a(\mu^2, \mu_0^2) = \exp\left( -\sum_b\int_{\mu_0^2}^{\mu^2}\frac{\textrm{d}\mu^{\prime 2}}{\mu^{\prime 2}}  \int_0^{z_M} \textrm{d}z\; zP_{ba}^R(z,\alpha_s) \right)\;.
\label{eq:RealSud}
\end{equation}
By unitarity, the Sudakov form factor is interpreted as the probability of evolving between the scales $\mu_0^2$ and $\mu^2$ without resolvable branchings. 
The initial distribution at the scale $\mu_0^2$ is factorized into a collinear part and a normalized Gaussian factor for the intrinsic transverse momentum $k_{\bot, 0}$, with the width defined by the parameter $q_s$:
\begin{equation}
    \tilde{\mathcal{A}}_a(x, k_{\bot,0}^2,\mu_0^2)=  x f_a(x,\mu_0^2)\cdot \frac{1}{ q_s^2}\exp\left(-\frac{ k_{\bot,0}^2}{ q_s^2}\right)\;.
    \label{eq:initialDistribution}
\end{equation}

The solution of Eq.~(\ref{EvolutionPB}) can be related to the parton distribution function after integration over the transverse momentum squared $k_{\bot}^2$:
\begin{equation}
\int_{0}^{\infty}\widetilde{A}_a(x,k_{\bot}^2,\mu^2) {\rm{d}}k_{\bot}^2 = \widetilde{f}_a(x, \mu^2)= x{f}_a(x, \mu^2). 
\end{equation}
If $z_M\approx 1$ and $\alpha_s(\mu^{\prime 2})$ are used, iTMDs correspond to standard DGLAP evolution. 

 In this work, two TMD sets are used: the lead TMD
\[\textrm{PB-EPPS16nlo$\_$CT14nlo$\_$Pb208-set2}\] from~\cite{Blanco:2019qbm}, and the proton TMD
\[\textrm{TMD-CT14nlo-start-set2},\] produced for the purpose of this work. Both of those TMDs are based on CT14NLO~\cite{Dulat:2015mca}. ``Set2'' in the names of these sets indicates that $\alpha_s(q_{\bot}^2)$ is used. 
For TMD-CT14nlo-start-set2, the starting distribution $\tilde{\mathcal{A}}_a(x, k_{\bot,0}^2,\mu_0^2)$ was constructed with a collinear part $f_a(x,\mu_0^2)$ taken from CT14NLO and a Gaussian part with $q_s=0.5$ GeV. This distribution was evolved then according to Eq.~(\ref{EvolutionPB}). 
The comparison of the distributions is shown in fig.~\ref{fig:partondensities-TMD-A}-\ref{fig:partondensities-TMD-B}. The differences are bigger at lower scales and biggest at large $x$.

\section{\label{Sec:Results}Results}
In this section we present numerical results for photon+jet production in p-p and p-Pb collisions at a center-of-mass energy of $14\mathrm{TeV}$, the jet within the central rapidity acceptance and the photon in the FoCal acceptance range. 
More precisely, we use
\begin{align}
E_{\mathrm{cm}}=14\mathrm{TeV}
&\quad,\quad
\Delta R_{j,\gamma}>0.4
\quad,
\notag\\
p_{Tj}>20\mathrm{GeV}
&\quad,\quad
-0.6<y_{j}<0.6
\quad,
\label{kinematics}\\
p_{T\gamma}>\{5,10,20\}\mathrm{GeV}
&\quad,\quad
3.2<y_{\gamma}<5.8
\quad,
\notag\end{align}
where the variable $y$ refers to rapidity, and $\Delta R_{j,\gamma}=\sqrt{(y_j-y_\gamma)^2+\Delta\Phi^2}$ and $\Delta\Phi$ is the (smallest) difference in azimuthal angle between the photon and the jet momentum.
All calculations were performed with the renormalization/factorization scale set to
$$
\mu_{R}=\mu_F = p_{T\gamma}+p_{Tj}
~.
$$

\begin{figure}

\includegraphics[width=0.75\linewidth]{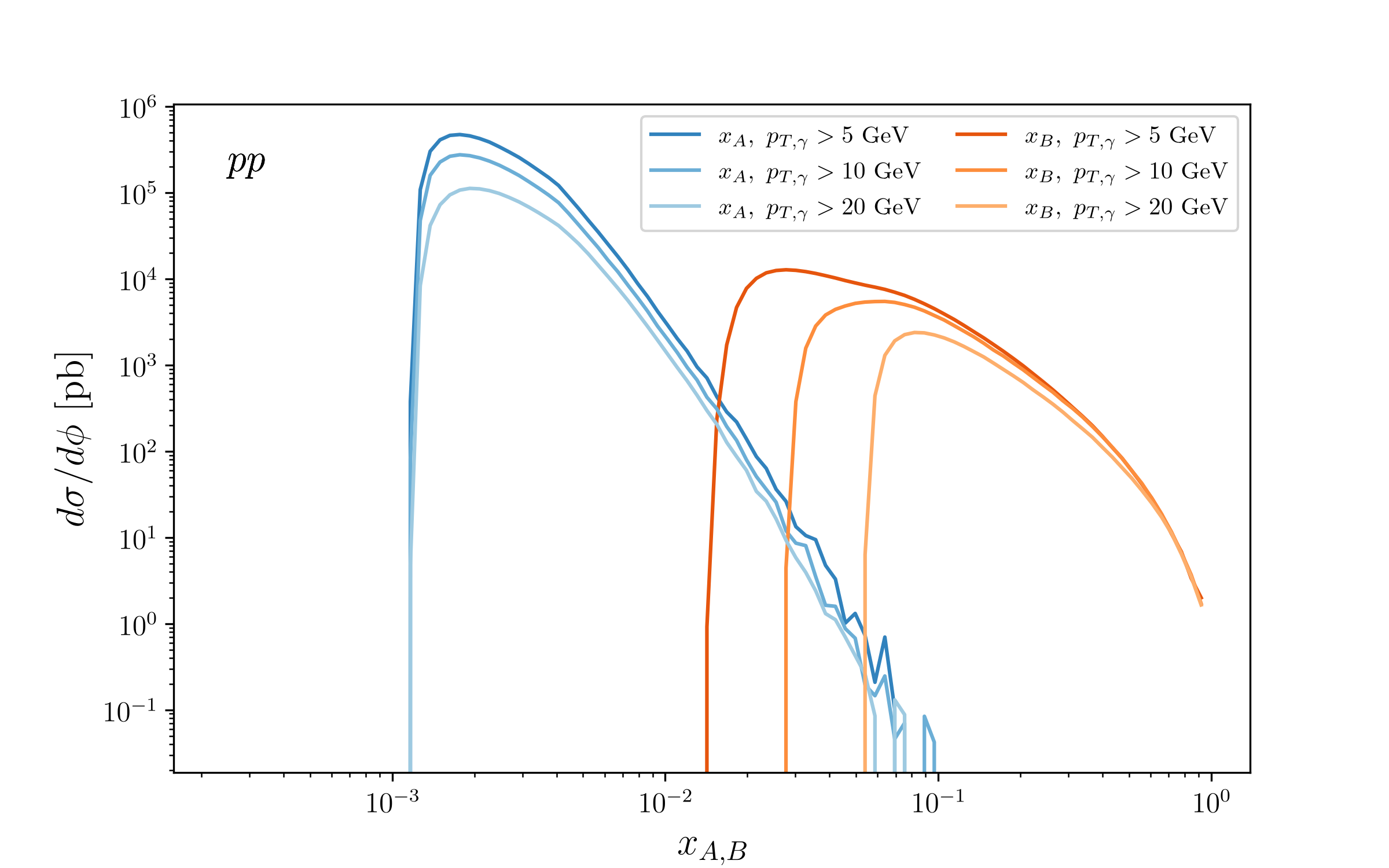}
   \caption{Distribution of longitudinal momentum fractions in colliding protons for different values of the minimum photon transverse momentum. The blue lines denote the distributions characterizing partons in protons with mostly low $x$ partons. The orange lines denote distribution of partons in protons with mostly large $x$ partons. }
\label{fig:xdistribution}
\end{figure}

In fig.~\ref{fig:xdistribution} we show that the chosen cuts result in probing proton (lead) on average at lower $x$ values than 
the projectile proton as needed for hybrid factorization to be applicable.  
Results for 3 different values of the minimum photon $p_T$ will be presented, while the minimum jet $p_T$ is fixed.

\begin{figure}
    \centering
    \includegraphics[width=0.49\linewidth]{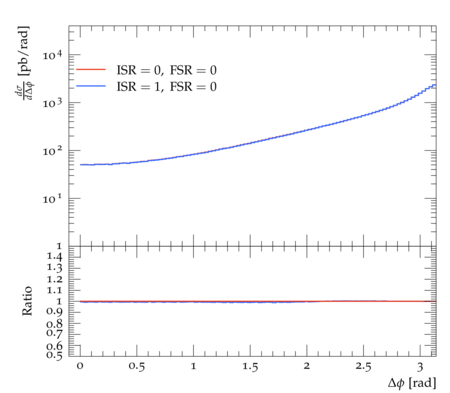}
    \includegraphics[width=0.49\linewidth]{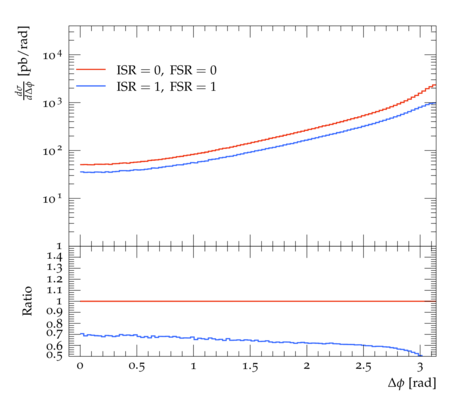}  
    \caption{Effect of showering compared to the parton-level results for proton. The distributions are those of $\Delta\Phi$ between the photon's transverse momentum and the leading jet's transverse momentum. On the left: no shower (red) compared to only ISR. On the right: no shower compared to both ISR and FSR switched on.}
\label{fig:Dphi-showeredresults-proton}
\end{figure}

\begin{figure}
    \centering
   \includegraphics[width=0.49\linewidth]{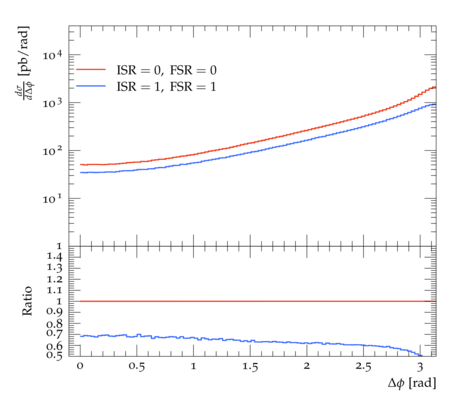}
   \includegraphics[width=0.49\linewidth]{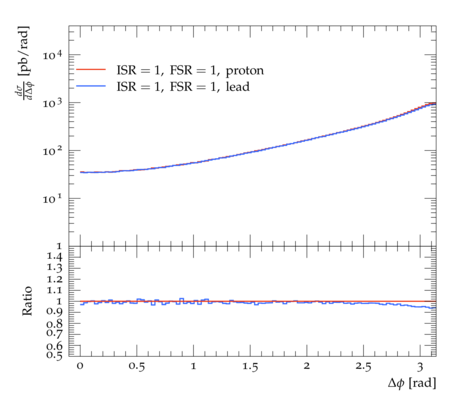}      
    \caption{Left: Effect of showering  (ISR and FSR on) compared to the parton-level results for lead.
    The distributions are those of $\Delta\Phi$ between the photon's transverse momentum and the leading jet's transverse momentum.
    Right: comparison of distributions of $\Delta\Phi$ between the photon's transverse momentum and the leanding jet's transverse momentum for proton and lead with both ISR and FSR switched on.
    }
    \label{fig:Dphi-showeredresults-lead}
\end{figure}

The effect of showering compared to the parton-level case for both proton and lead is illustrated in fig.~\ref{fig:Dphi-showeredresults-proton}-~\ref{fig:Dphi-showeredresults-lead}.
It concerns distribution of $\Delta\Phi$ between the leading jet and the photon. In the appendix we present results for transverse momentum distributions and rapidity distributions.
On the left of fig.~\ref{fig:Dphi-showeredresults-proton} we compare the result without shower (red) with the result using only ISR (blue). The result without shower is taken as reference in the ratio plots. As can be seen, ISR plays a rather small role and only at small $\Delta \Phi$. The ISR effects are properly captured already at the parton level thanks to off-shell matrix elements in combination with the TMDs. On the right of fig.~\ref{fig:Dphi-showeredresults-proton}, the result including FSR is shown, and it appears to be important especially at large $\Delta \Phi$. 

\begin{figure}
    \centering
    \includegraphics[width=0.49\linewidth]{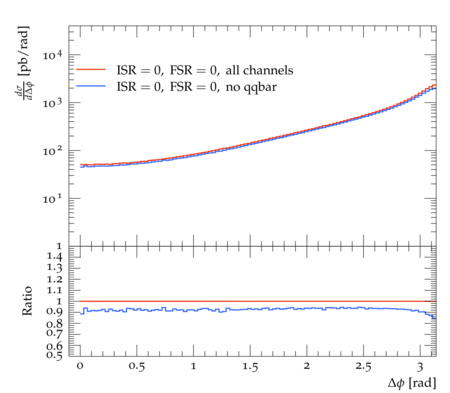}
    \includegraphics[width=0.49\linewidth]{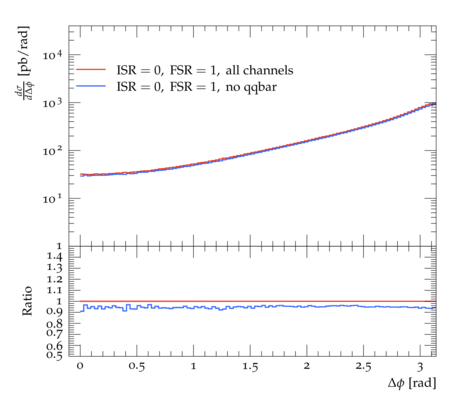} \\
        \includegraphics[width=0.49\linewidth]{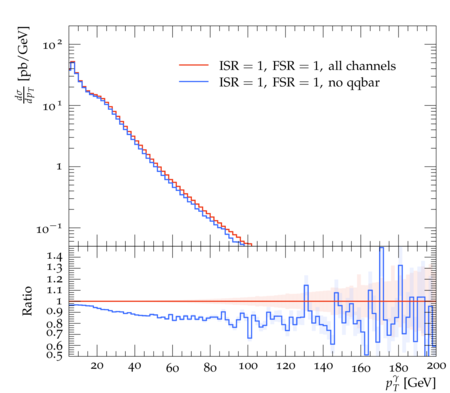}
    \caption{The size of the contribution from the $q\bar{q}$ channel for different observables.}
   \label{fig:with-vs-without-qqbar}
\end{figure}

The left of fig.~\ref{fig:Dphi-showeredresults-lead} shows parton-level vs showered result using lead, and the right repeats the showered results for proton (red) and lead (blue). In this ratio plot the proton result is the reference.
The lead cross section is slightly lower than for the proton. 
In the fig.~\ref{fig:Dphi-showeredresults-proton}-~\ref{fig:Dphi-showeredresults-lead}, the photon's minimum transverse momentum is set to $5$ GeV, and the jet's minimum transverse momentum is set to $20$ GeV.
Comparison between photon minimum $p_T$ of $5$, $10$, and $20$ GeV (while keeping the jet's minimum $p_T$ at $20$ GeV) is shown in the appendix in fig.~\ref{fig:showeredresults-photonsCuts-dphi}-\ref{fig:showeredresults-photonsCuts-B}. 
An additional study was conducted to assess the size of the contribution of the $q\bar{q}$ channel, shown in fig.~\ref{fig:with-vs-without-qqbar}. Generally, it amounts to approximately 10\% of the studied cross sections and it is mostly constant contribution across the bins. However, there are two interesting effects observed.
Firstly, there is a small change in the shape of the $\Delta\Phi$ distribution at large $\Delta\Phi$, smeared away by FSR.
Secondly, the spectra for the photon $p_T$ with and without $q\bar{q}$ have different shapes, and the difference is larger than 10\%. 

\newlength{\mylength}
\setlength{\mylength}{0.49\linewidth}
\begin{figure}
    \centering
    \includegraphics[width=\mylength]{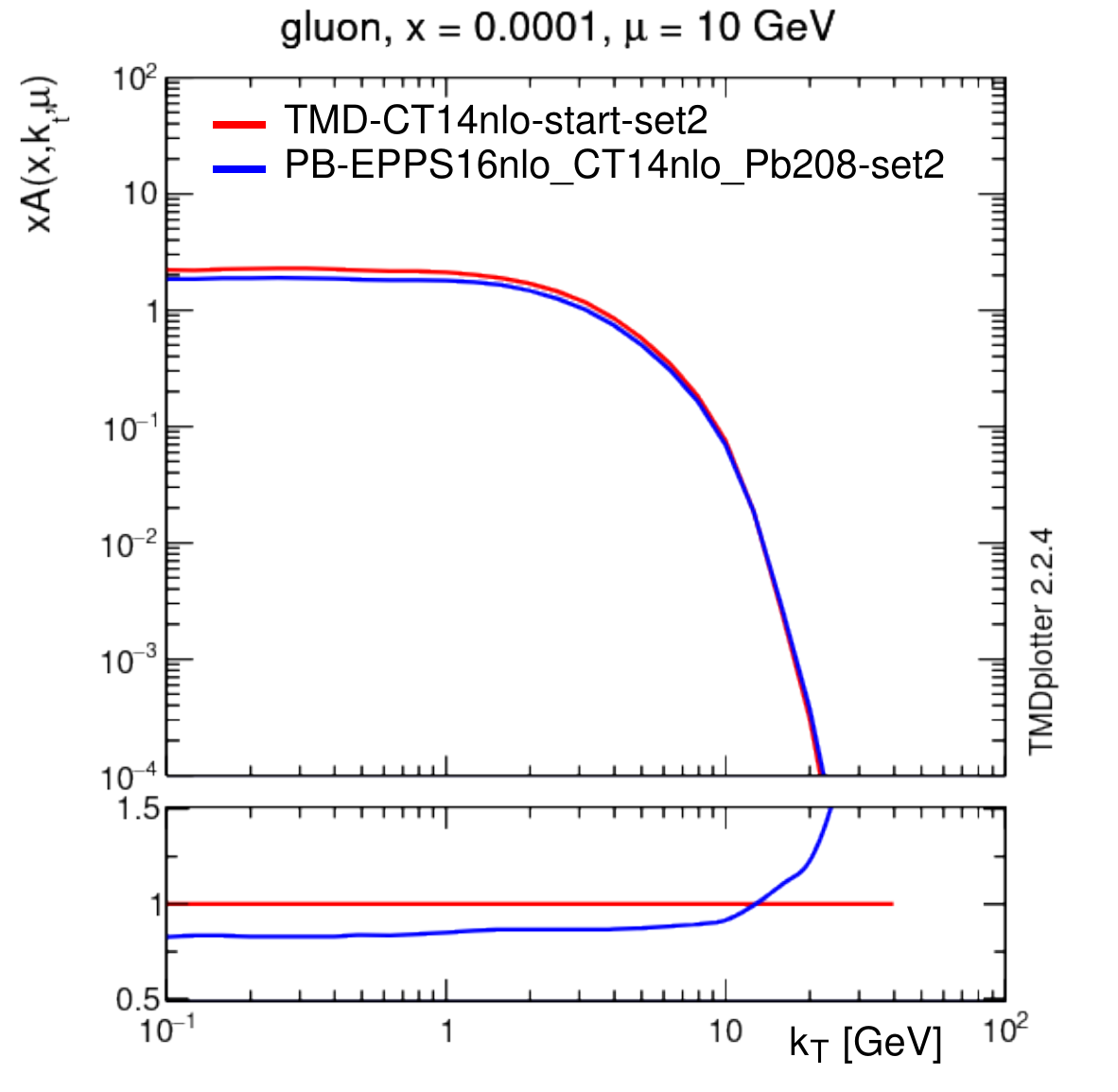}
    \includegraphics[width=\mylength]{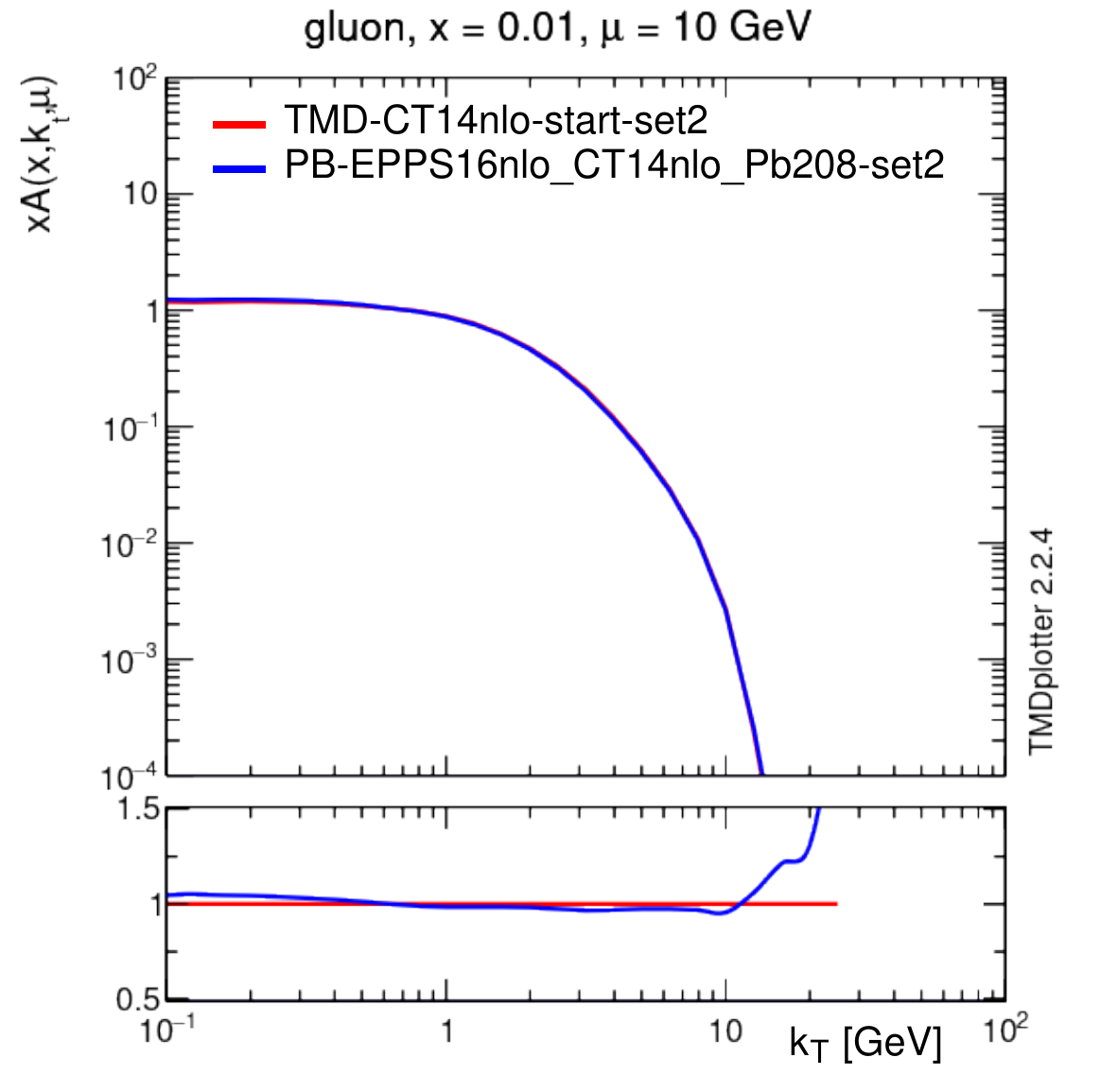}\\
    \includegraphics[width=\mylength]{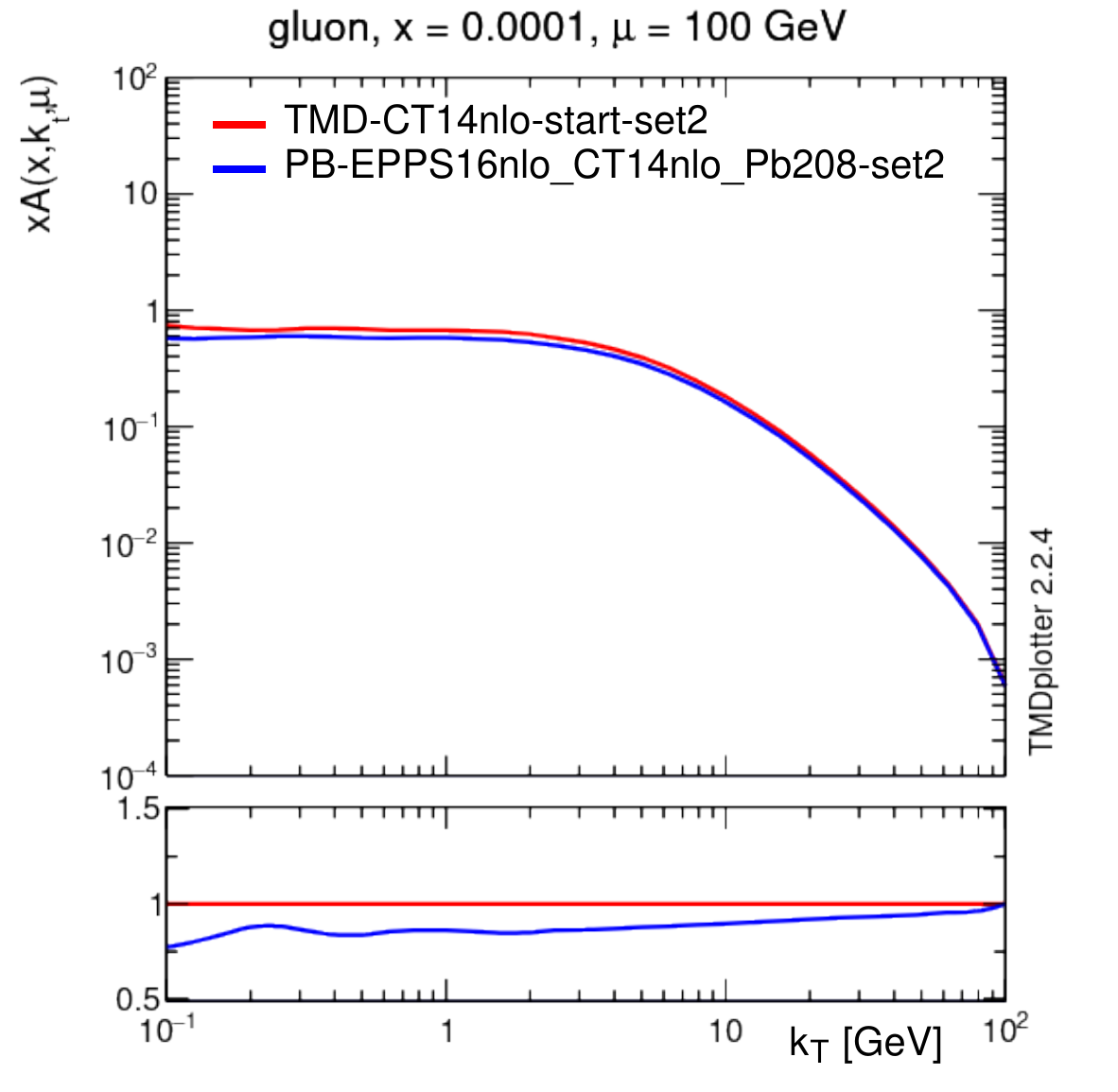}
    \includegraphics[width=\mylength]{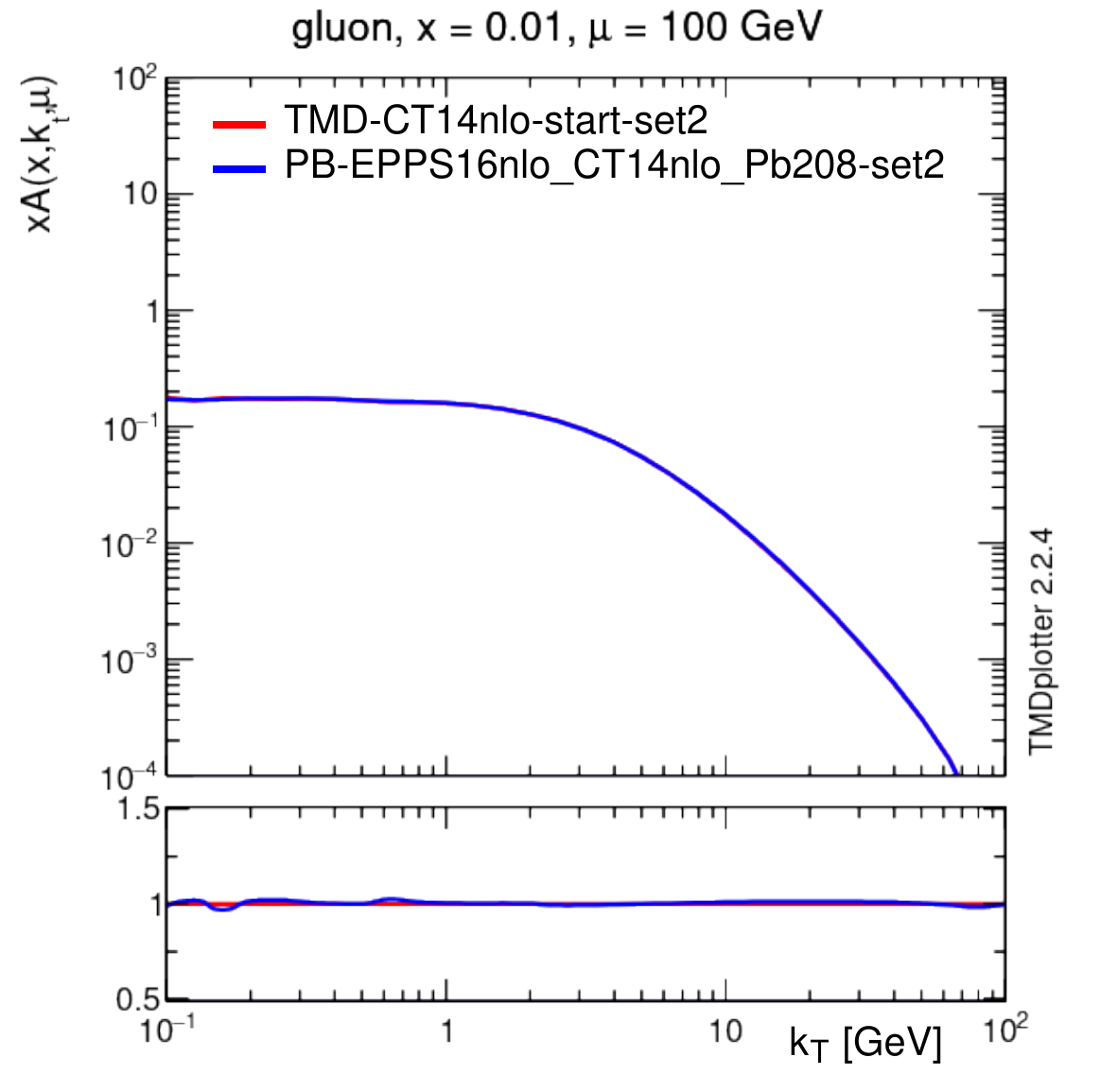}\\
    \caption{Comparison of the TMD parton densities PB-EPPS16nlo$\_$CT14nlo$\_$Pb208-set2 ~\cite{Blanco:2019qbm} and TMD-CT14nlo-start-set2 as functions of $|k_{\bot}|$, for gluon, at different scales and $x$ values. }
    \label{fig:partondensities-TMD-A}
\end{figure}
\begin{figure}
    \centering
    \includegraphics[width=\mylength]{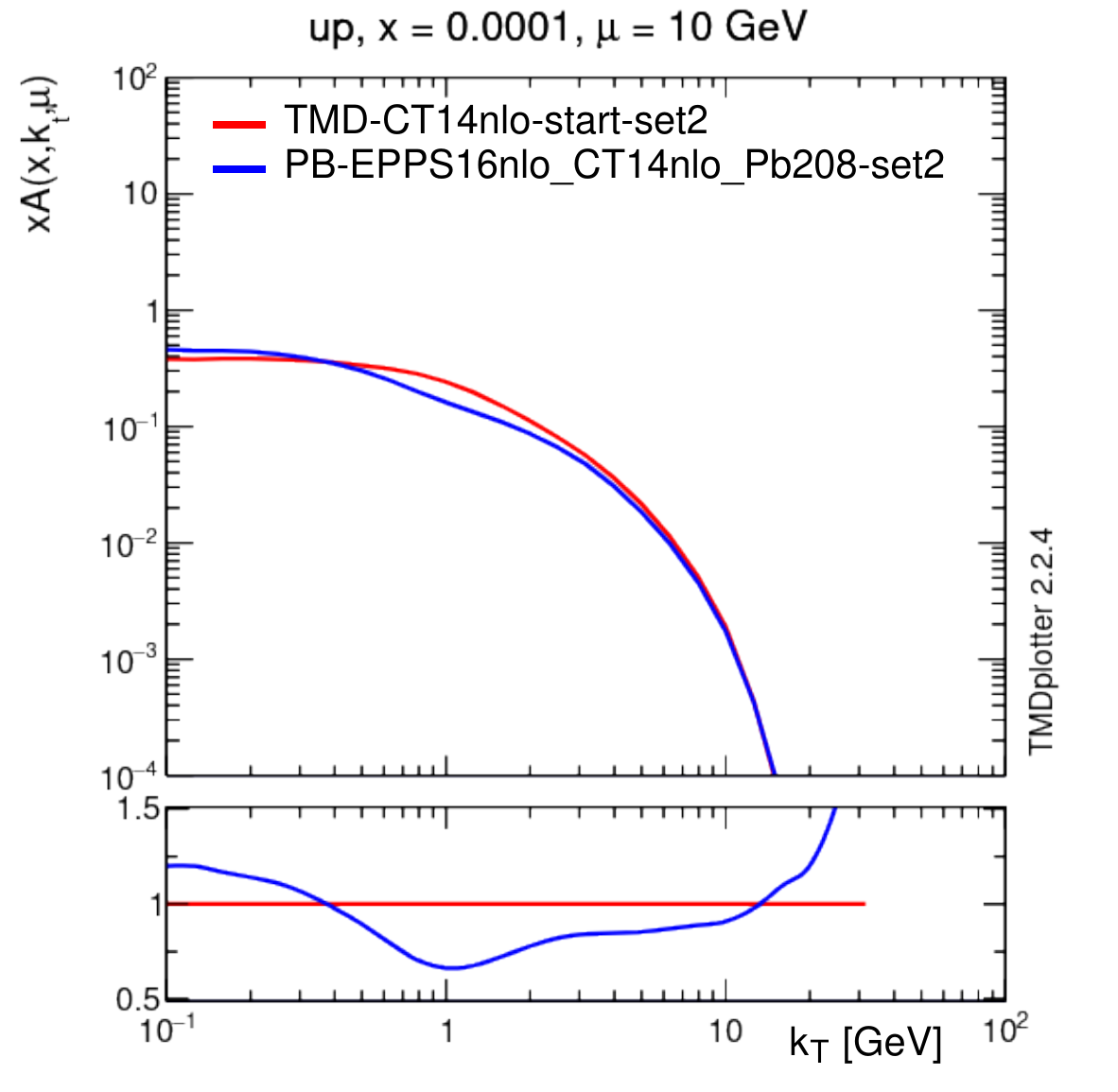}
    \includegraphics[width=\mylength]{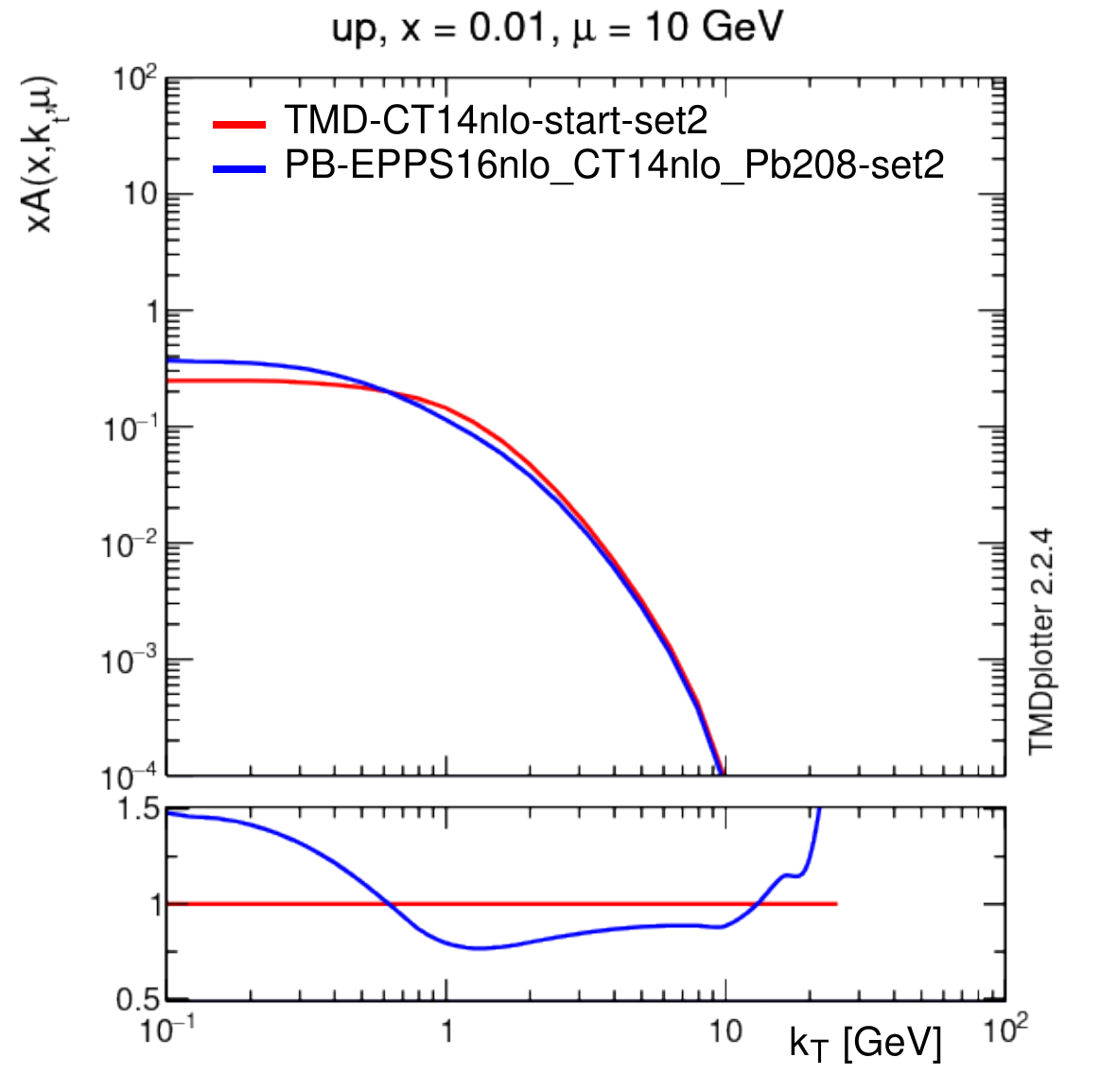}\\
    \includegraphics[width=\mylength]{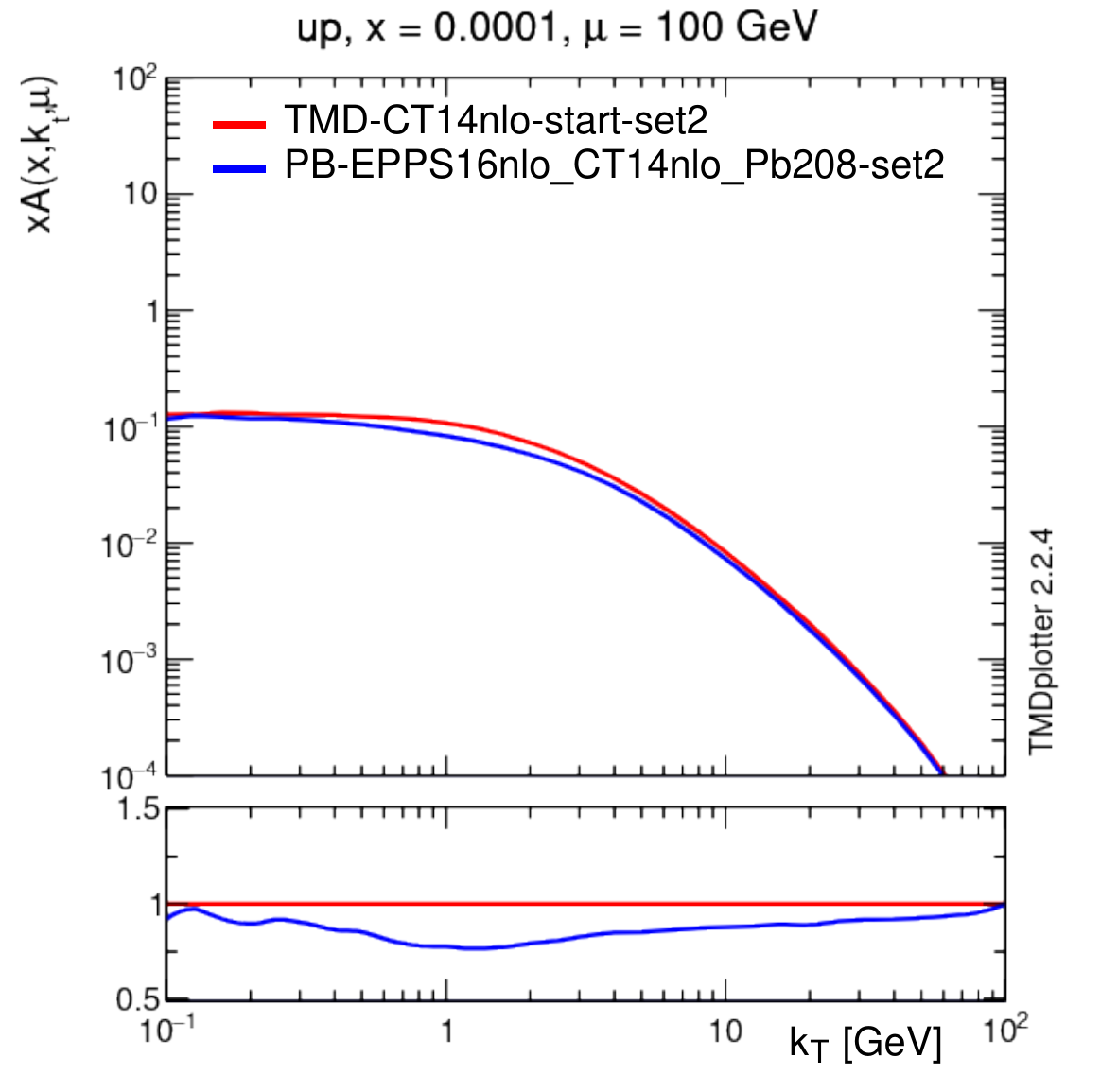}
    \includegraphics[width=\mylength]{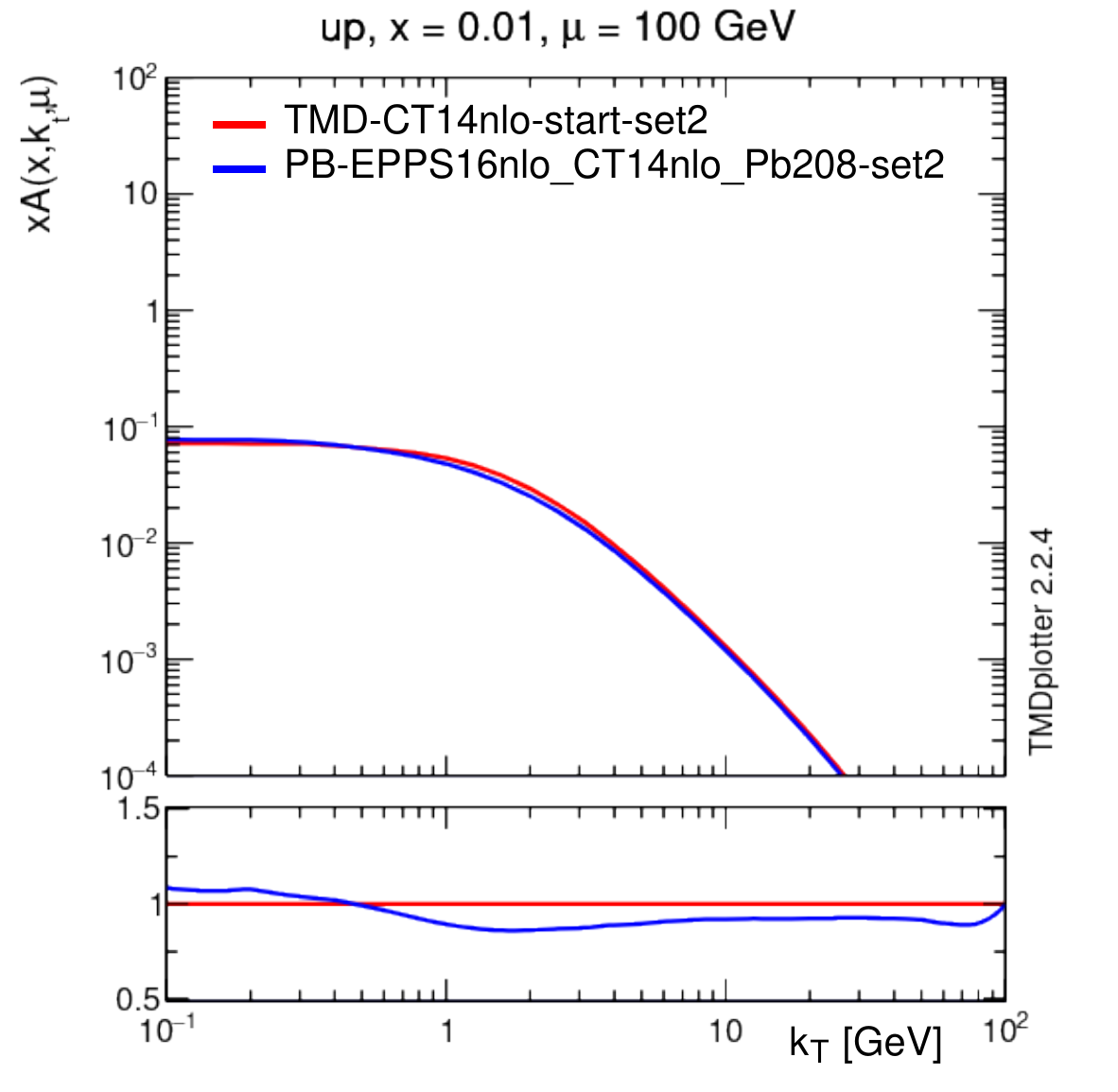}
    \caption{Comparison of the TMD parton densities PB-EPPS16nlo$\_$CT14nlo$\_$Pb208-set2 ~\cite{Blanco:2019qbm} and TMD-CT14nlo-start-set2 as functions of $|k_{\bot}|$, for up quark, at different scales and $x$ values. }
    \label{fig:partondensities-TMD-B}
\end{figure}

\begin{figure}
    \centering
           \includegraphics[width=\mylength]{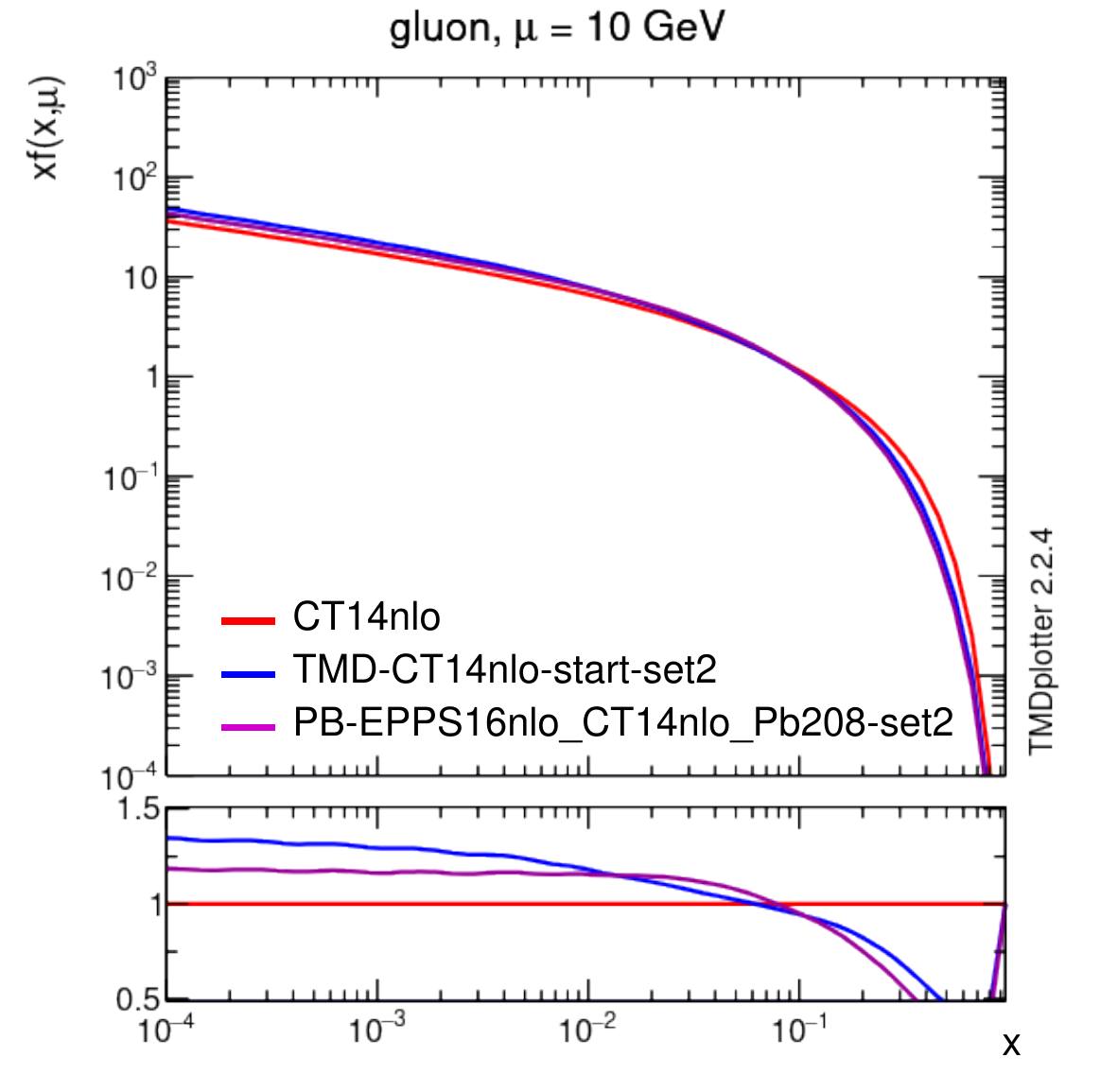}
        \includegraphics[width=\mylength]{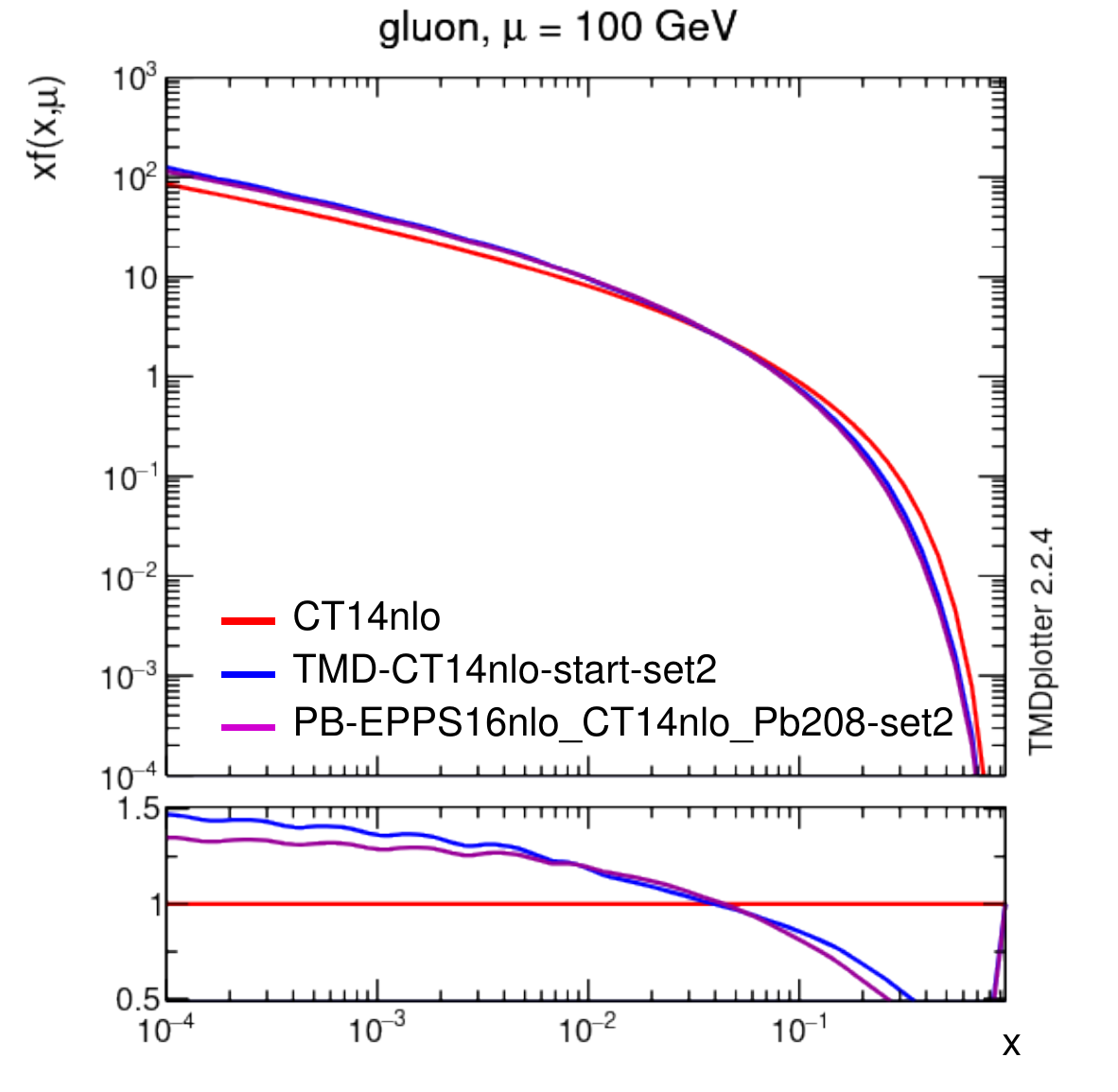}\\
    \includegraphics[width=\mylength]{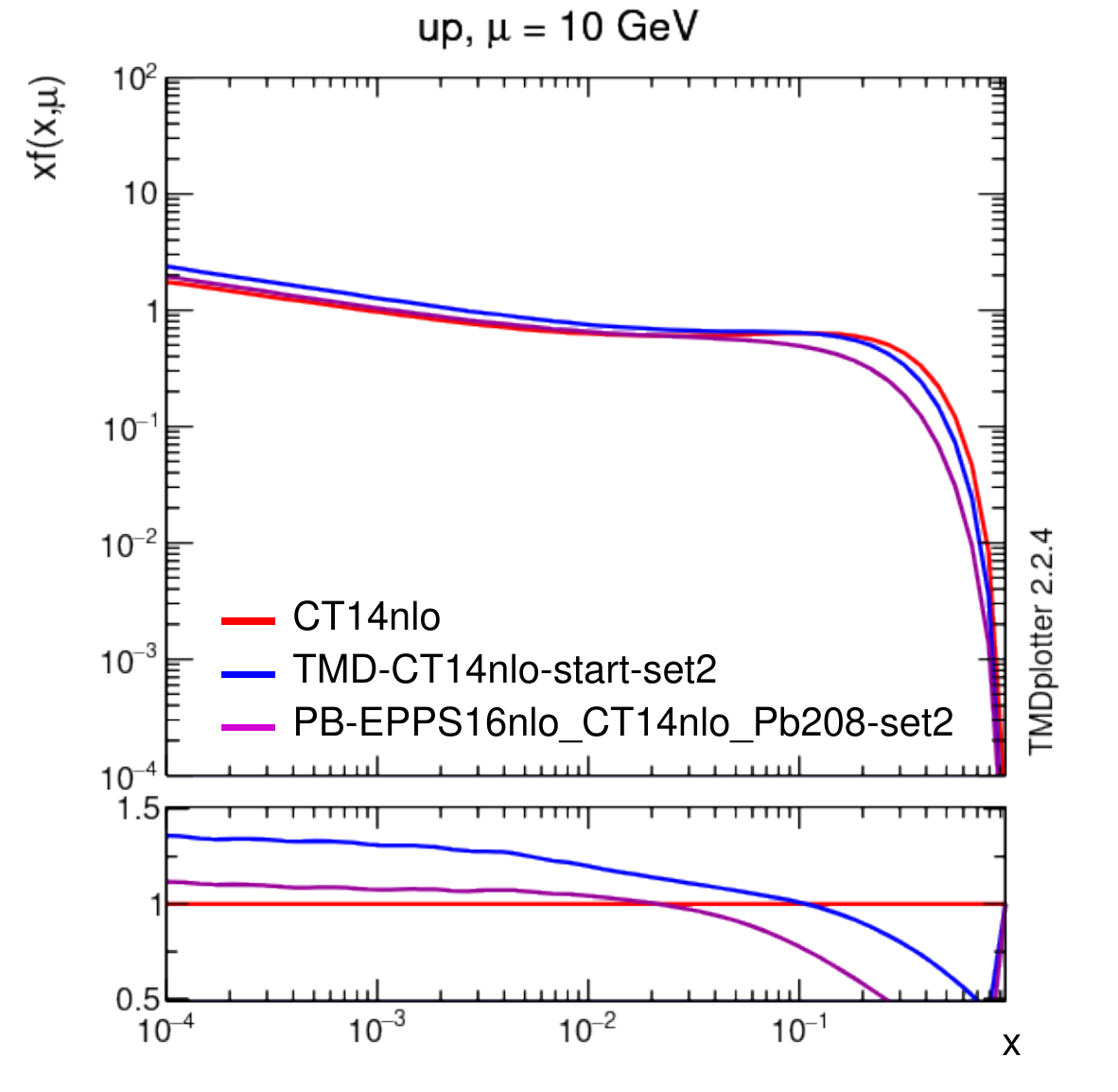}
        \includegraphics[width=\mylength]{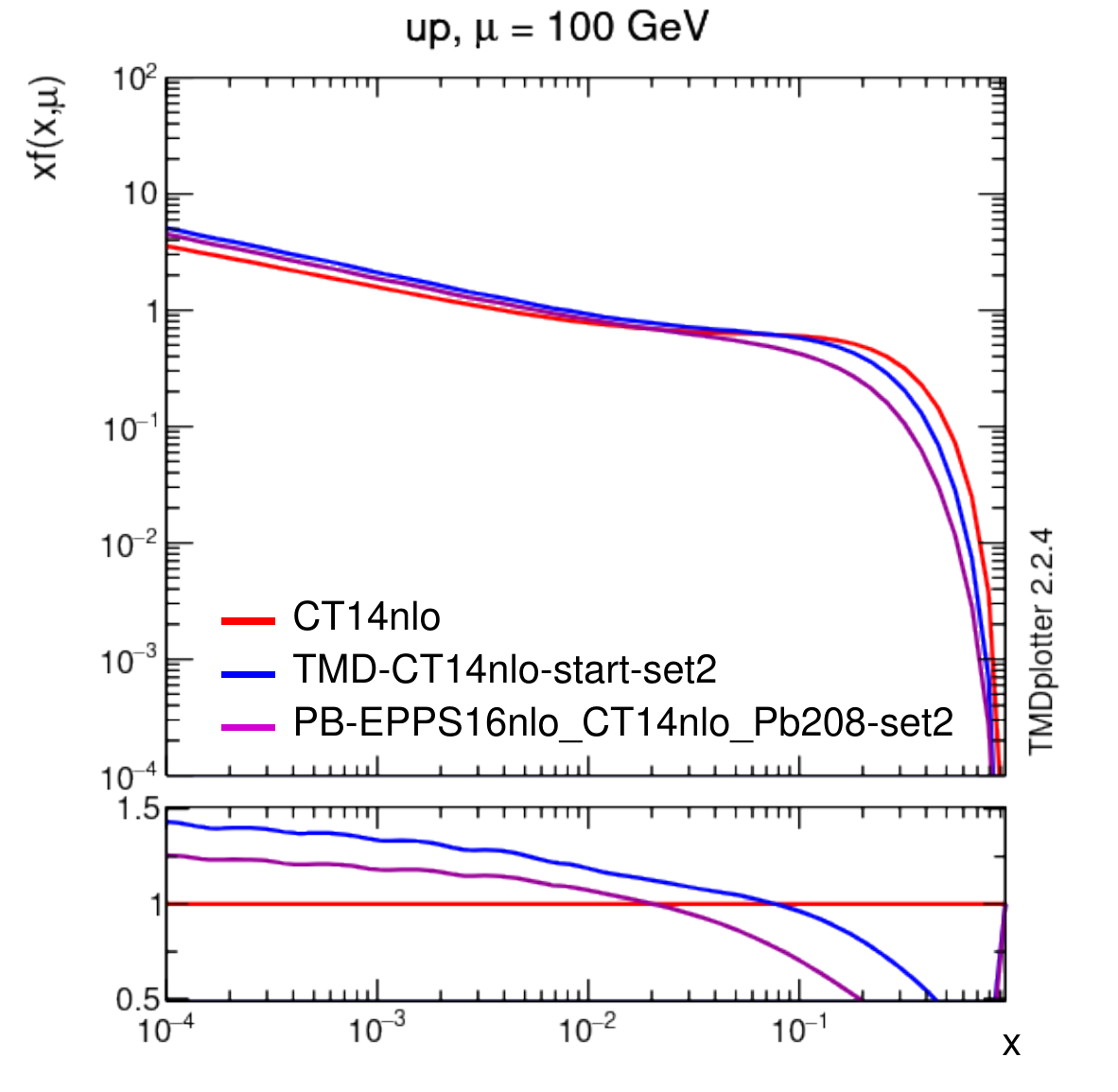}
    \caption{Comparison of the iTMD parton densities PB-EPPS16nlo$\_$CT14nlo$\_$Pb208-set2 ~\cite{Blanco:2019qbm} and TMD-CT14nlo-start-set2 as functions of $x$, for gluon and up quark, at the different scales. }
    \label{fig:partondensities-iTMD}
\end{figure}



\section{\label{Sec:Summary}Summary and conclusions}
In this paper, we have studied the production of a forward prompt
photon associated with a central jet in p+p and p+Pb collisions
within the rapidity acceptance of FoCal and the central ALICE detector.
We have used hybrid $k_T$-factorization together with TMD parton densities
obtained within the Parton Branching method, which account for the
dependence on the hard scale, transverse momentum and longitudinal
momentum fraction, as well as for transitions between quarks and
gluons. The latter are usually neglected in low-$x$ calculations, be it in the context of BFKL or CGC.
The calculations were performed using the \KaTie\ and CASCADE
Monte Carlo generators. This allowed us to account for the
off-shellness of the low-$x$ parton, exact kinematics, and
initial- and final-state parton showers.
We have demonstrated that, with an appropriate choice of scale,
the effects of initial-state radiation on the observables studied
here are largely accounted for already at the parton level by
the TMD parton densities and off-shell matrix elements see also \cite{Bury:2017jxo}. This suggests that with appropriate choice of scale the calculations that use TMD parton densities and matrix elements that depend on transverse momenta might be sufficient even in more general settings like ITMD or CGC. 
The additional initial-state shower has only a marginal effect
on the azimuthal correlations. Final-state radiation, on the
other hand, leads to a substantial suppression of the cross
section, particularly in the back-to-back region.

We have also investigated the contribution of the quark-antiquark
annihilation channel. It amounts to approximately 10\% of the
cross section for most of the observables studied, with a more
pronounced dependence on the transverse momentum of the photon.

Finally, we have investigated nuclear effects by comparing
the cross sections in p+p and p+Pb collisions. We observe a
small suppression of the cross section in p+Pb collisions,
which originates from nuclear modifications of the parton
densities. 
The effect of final-state radiation on the azimuthal
distributions is considerably larger than the nuclear modifications observed in our study, which underlines the importance of accounting consistently for parton showers in phenomenological
studies of forward photon--central jet production.
The evolution equations used in this work
are linear, and our results provide a baseline for future comparisons
with predictions accounting for nonlinear small-$x$ evolution.

\subsection*{Acknowledgments}
We thank  
H.~Jung, 
 for fruitful discussions and technical support.
 A. Lelek acknowledges funding from the Research Foundation-Flanders 
FWO (application number: 1278325N).

\section*{Appendix}
\begin{figure}[th!]
    \centering
    \includegraphics[width=0.49\linewidth]{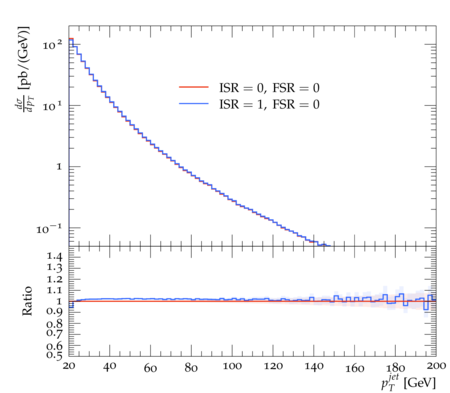}
     \includegraphics[width=0.49\linewidth]{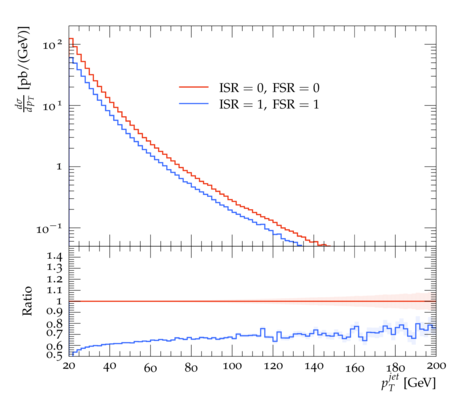}\\  
    \includegraphics[width=0.49\linewidth]{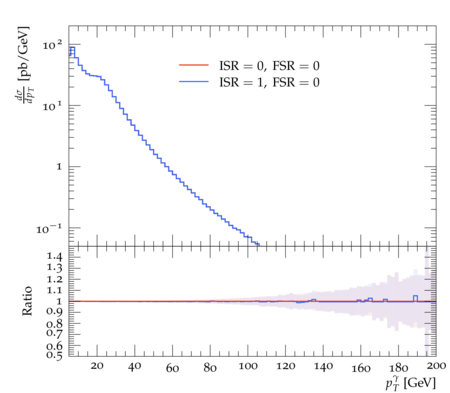}
    \includegraphics[width=0.49\linewidth]{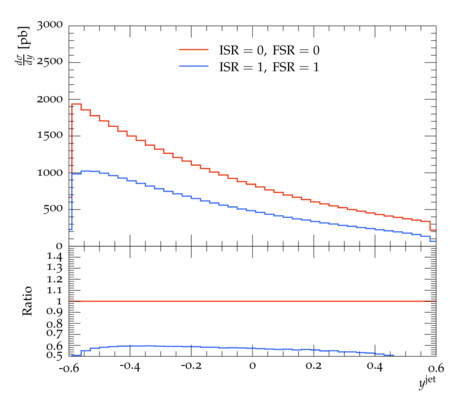}
    \caption{Effect of showering compared to the parton-level results for proton. Left: 
    ISR on and FSR off. Right:
    both showers turned on. Upper row: leading jet's transverse momentum. Lower row: photon's transverse momentum.}
  \label{fig:showeredresults-proton-A}
\end{figure}

\begin{figure}[th!]
    \centering        
    \includegraphics[width=0.49\linewidth]{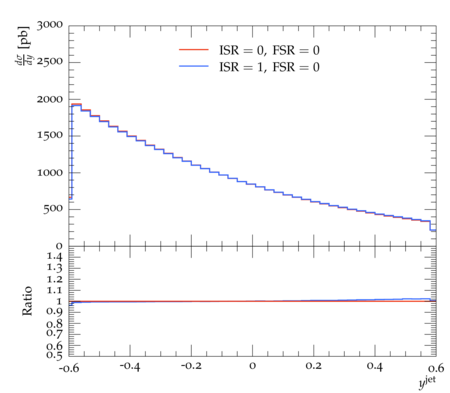}
    \includegraphics[width=0.49\linewidth]{Showered-ptscale/jet_y-pp_cutjet20ph5_withqqbar_qs05-ptscale-lhescale0-Nov26-ISR1-FSR1-vsShowerOff.png}\\     
    \includegraphics[width=0.49\linewidth]{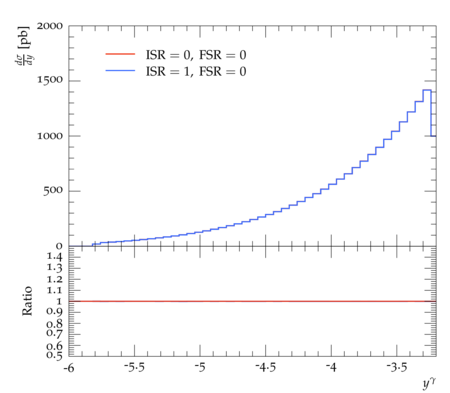}   
    \includegraphics[width=0.49\linewidth]{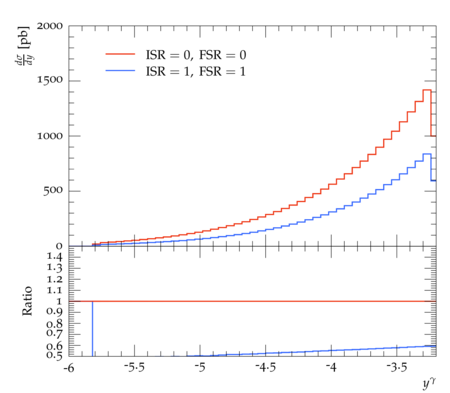}
    \caption{Effect of showering compared to the parton-level results for proton. Left: 
    ISR on and FSR off. Right:
    and both showers turned on. Upper row: leading jet's rapidity. Lower row: photon's rapidity.}
  \label{fig:showeredresults-proton-B}
\end{figure}

\begin{figure}[th!]
   \centering
    \includegraphics[width=0.49\linewidth]{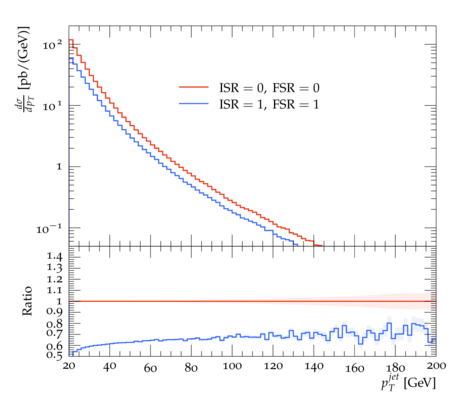}
    \includegraphics[width=0.49\linewidth]{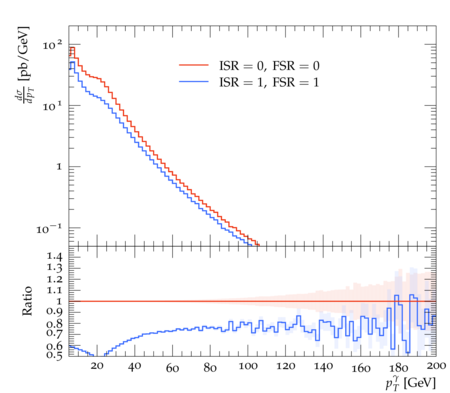}\\
    \includegraphics[width=0.49\linewidth]{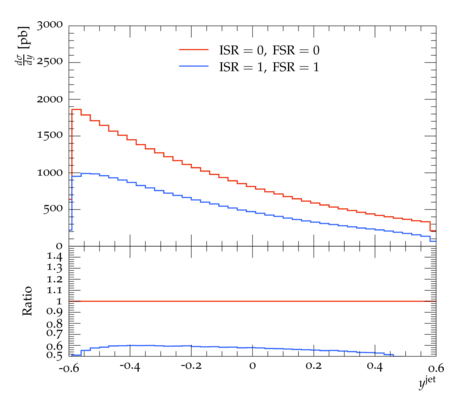}
    \includegraphics[width=0.49\linewidth]{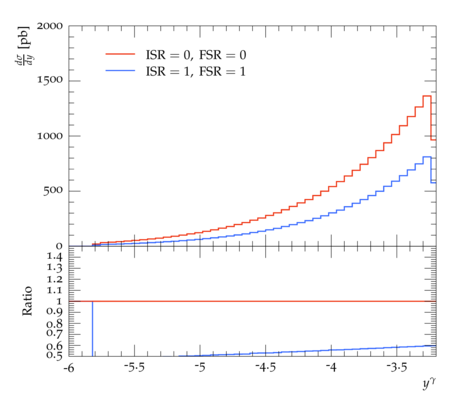}  
   \caption{Effect of showering  (ISR and FSR on) compared to the parton-level results for lead.
    Upper row: leading jet's transverse momentum, the photon's transverse momentum. Lower row: the leading jet's rapidity, and the photon's rapidity. }
  \label{fig:showeredresults-lead}
\end{figure}

\begin{figure}[th!]
    \centering
    \includegraphics[width=0.49\linewidth]{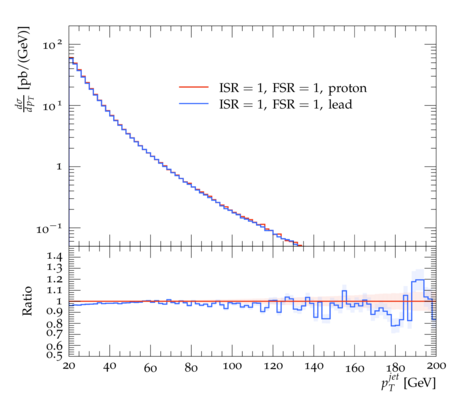}
    \includegraphics[width=0.49\linewidth]{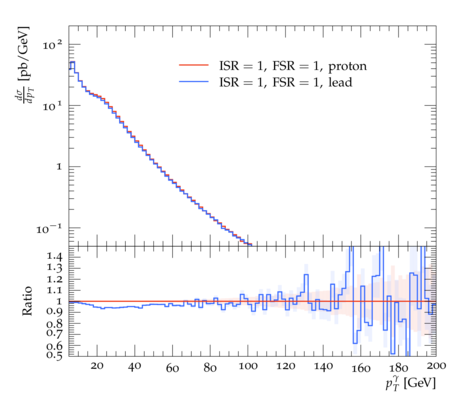}\\
    \includegraphics[width=0.49\linewidth]{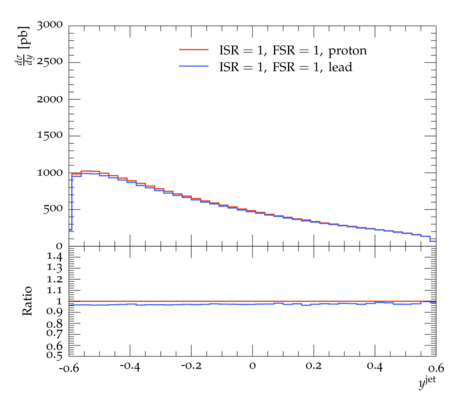}
    \includegraphics[width=0.49\linewidth]{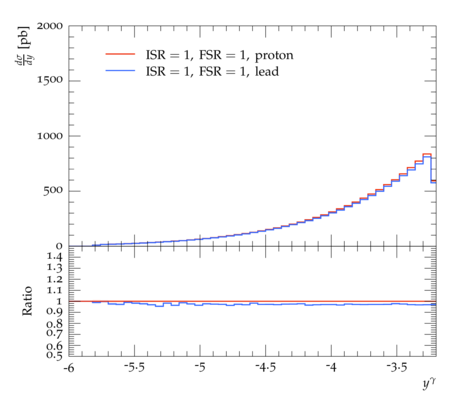}  
    \caption{Effect of showering for proton and lead. 
    Upper row: leading jet's transverse momentum, the photon's transverse momentum. Lower row: the leading jet's rapidity, and the photon's rapidity. }
   \label{fig:showeredresults-protonvslead}
\end{figure}

The effect of showering compared to the parton-level case is illustrated in fig.~\ref{fig:showeredresults-proton-A}-\ref{fig:showeredresults-lead} for the transverse momentum distributions and rapidity distributions for both the leading jet and the photon.
ISR  does not affect $y$ distributions or the photon's $p_T$, and it affects the jet's $p_T$ only marginally; the effects are properly captured at the parton level thanks to off-shell matrix elements in combination with the TMDs. FSR changes the $p_T$ and rapidity distributions significantly. 
The ratio of the proton and lead results in shown in fig.~\ref{fig:showeredresults-protonvslead}; the lead cross section is slightly lower than for the proton. 

\begin{figure}[th!]
    \centering
    \includegraphics[width=0.49\linewidth]{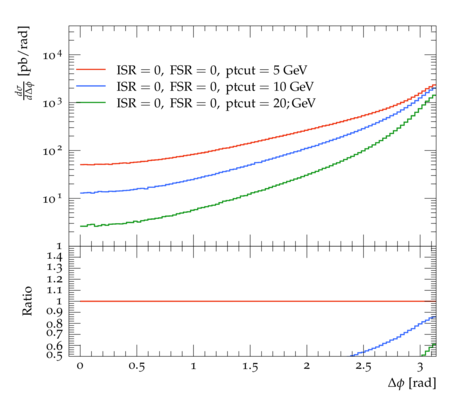}
    \includegraphics[width=0.49\linewidth]{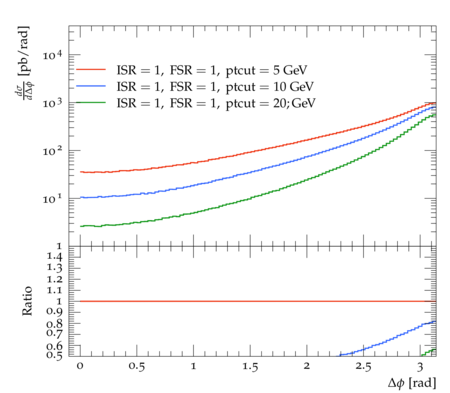}\\  
    \caption{Effect of showering for different photon's $p_T$ cuts on the $\Delta\Phi$ distribution in proton collisions (left) and proton-lead collisions (right).}
    \label{fig:showeredresults-photonsCuts-dphi}
\end{figure}

\begin{figure}[th!]
    \centering
   \includegraphics[width=0.49\linewidth]{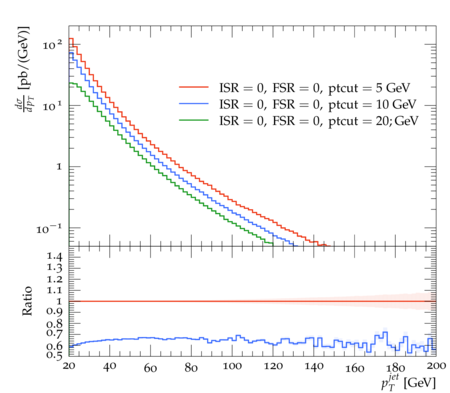}
    \includegraphics[width=0.49\linewidth]{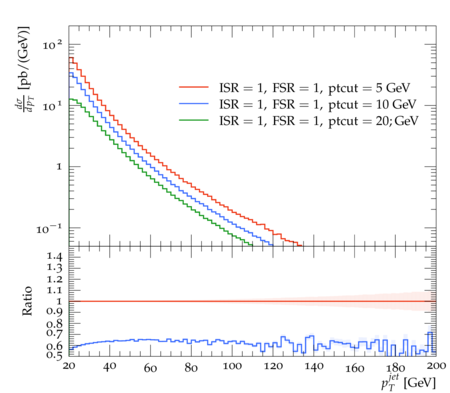}\\   
    \includegraphics[width=0.49\linewidth]{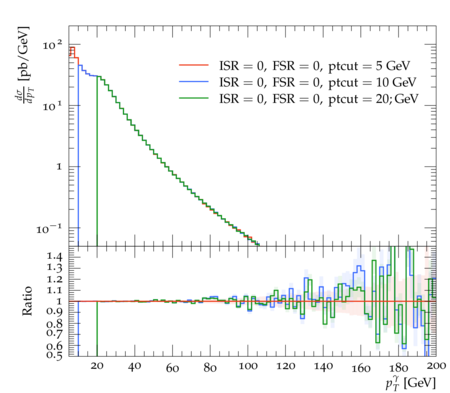}
    \includegraphics[width=0.49\linewidth]{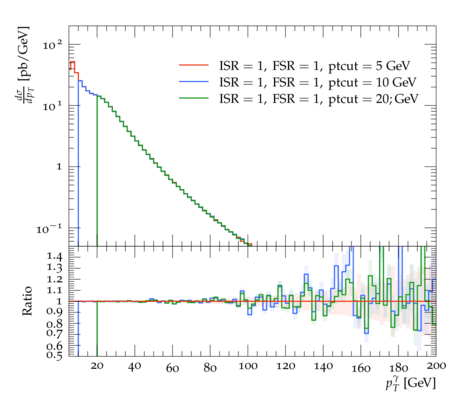}
    \caption{Effect of showering for different photon's $p_T$ cuts in proton collisions (left) and proton-lead collisions (right). 
  Upper row: the leading jet's transverse momentum. Lower row: the photon's transverse momentum.}
    \label{fig:showeredresults-photonsCuts-A}
\end{figure}

\begin{figure}[th!]
    \centering   
    \includegraphics[width=0.49\linewidth]{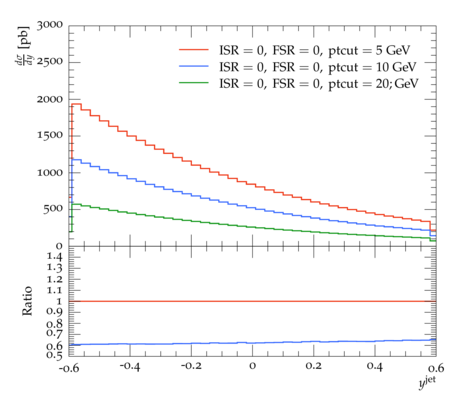}
   \includegraphics[width=0.49\linewidth]{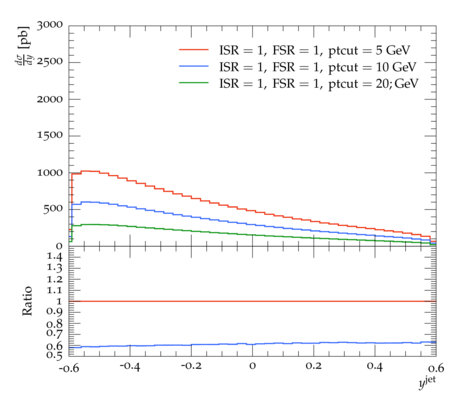}\\    
   \includegraphics[width=0.49\linewidth]{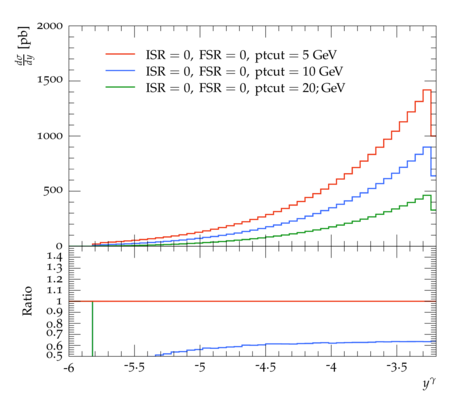}
    \includegraphics[width=0.49\linewidth]{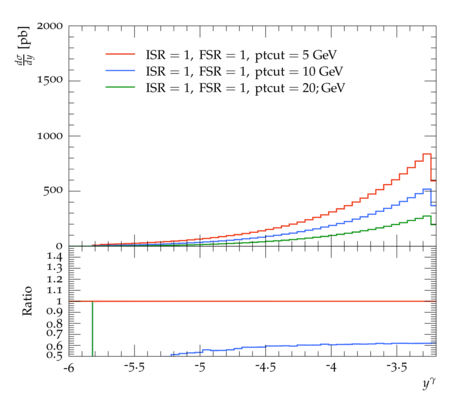}  
    \caption{Effect of showering for different photon's $p_T$ cuts in proton collisions (left) and proton-lead collisions (right). 
  Upper row: the leading jet's rapidity. Lower row: the  photon's rapidity. }
    \label{fig:showeredresults-photonsCuts-B}
\end{figure}

In fig.~\ref{fig:showeredresults-proton-A}-\ref{fig:showeredresults-protonvslead}, the photon's minimum transverse momentum is set to $5$ GeV, and the jet's minimum transverse momentum is set to $20$ GeV. Comparison between photon minimum $p_T$ of $5$, $10$, and $20$ GeV (while keeping the jet's minimum $p_T$ at $20$ GeV) is shown in fig.~\ref{fig:showeredresults-photonsCuts-dphi}-\ref{fig:showeredresults-photonsCuts-B}. 
The motivation for varying the minimum transverse momentum of
the photon while keeping that of the jet fixed is to investigate
the sensitivity of the azimuthal correlations to the transverse
momentum imbalance of the final-state particles. Indeed, at the
parton level, in the back-to-back limit, the transverse momentum
of the incoming off-shell parton is given by
$k_T=|p_{T\gamma}-p_{Tj}|$. Consequently, even in the
back-to-back configuration, asymmetric transverse momentum
cuts allow for contributions from relatively large values of
$k_T$.



\clearpage
\bibliographystyle{JHEP} 
\bibliography{references}

\end{document}